# Rational design of a candidate cobalt-pnictide superconductor

Yufei Huang[1] and Zhiping Yin[1, 2, 3, *]

[1]School of Physics and Astronomy, Beijing Normal University, Beijing 100875, China
[2]Key Laboratory of Multiscale Spin Physics (Ministry of Education), Beijing Normal University, Beijing 100875, China
[3]Center for Advanced Quantum Studies, Beijing Normal University, Beijing 100875, China

**ABSTRACT** The continued discoveries of unconventional high-temperature superconductivity in cuprates, iron pnictides, and nickelates raise the possibility that this phenomenon is widespread, if not ubiquitous, across transition-metal (TM) materials. This inspires us to rationally design a candidate unconventional superconductor among transition-metal compounds. Here we focus on the cobalt pnictide BaCoAsO, an analogue of the well-studied LaFeAsO system. We perform a global structure search using a particle-swarm algorithm and identify the lowest-enthalpy crystal structure, which features the same TM-As layers characteristic of iron pnictides. The electronic structure is investigated using a combination of density functional theory and dynamical mean-field theory (DFT+DMFT). While the dominant orbital switches to Co $3d_{x^2-y^2}$, the material exhibits Fermi-surface pockets centered at the Brillouin-zone center and corners, similar to those in most iron pnictides. Spin dynamics are further investigated using DFT+DMFT including the two-particle vertex correction. In the parent compound, we find coexisting ferromagnetic and antiferromagnetic spin fluctuations, whose relative strengths are highly sensitive to the structural parameters, especially the As height. In particular, the low-energy spin excitations are concentrated at the commensurate wave vector (H, K) = (1, 0), a hallmark of most iron-based superconductors. Upon hole doping, the low-energy ferromagnetic spin excitations are strongly suppressed and become negligible, whereas the strong commensurate antiferromagnetic spin fluctuations are retained. Both the overall dispersion and the low-energy distribution on the HK plane in hole-doped BaCoAsO closely resemble the spin excitations in superconducting K-doped $BaFe_2As_2$. These findings highlight the crucial role of pnictogen height and doping in manipulating spin fluctuations in BaCoAsO and suggest that hole-doped BaCoAsO is a promising candidate for unconventional high-temperature superconductivity.

## I. INTRODUCTION

Searching for high temperature superconductors has been at the forefront of condensed matter physics for more than a century. Matthias’s empirical rules provided a practical heuristic framework for identifying candidate conventional superconductors. They favor superconductivity in materials of high crystal symmetry and a large electronic density of states at the Fermi level, while deeming the presence of oxygen, magnetic order, or insulating character to be detrimental [1]. The oxygen criterion was challenged in 1975 by the discovery of superconductivity in the bismuthate oxide $BaPb_{1-x}Bi_xO_3$ [2], and was further undermined by the 1986 discovery of the first high-$T_c$ cuprate [3] together with the related oxide superconductor $(Ba, K)BiO_3$ [4]. More fundamentally, doped cuprates—whose undoped parents are antiferromagnetic (AFM) Mott insulators [5]—and iron pnictides [6,7], in which itinerant $3d$ electrons are inherently magnetic, collectively violate the prohibitions against insulating and magnetic character. These counterexamples motivated a conceptual reassessment of the original criteria: magnetism need not act solely as a pair-breaking perturbation but may instead provide the very interaction that mediates Cooper pairing. In this spirit, antiferromagnetic spin fluctuations [8,9] have become the leading candidate pairing glue in a broad class of unconventional superconductors [10].

In 2019, superconductivity in an infinite-layer nickelate, another material possessing magnetic $3d$ ions, was discovered [11]. The motivation behind this work was to realize a nickelate analogue of the cuprate superconductors. Monovalent nickel has the same nominal occupancy of the $3d$ orbitals as divalent copper in the cuprates, and both $NiO_2$ and $CuO_2$ layers adopt square-planar coordination, leading to strong hybridization between the $3d_{x^2-y^2}$ and O $2p_\sigma$ orbitals. For these reasons, theoretical predictions of superconductivity in this class of materials were made in 1999 [12], yet it was not until two decades later that researchers were able to synthesize infinite-layer nickelates and experimentally establish the presence of superconductivity [11].

Motivated by this line of inquiry, a natural question arises: can we identify another high-$T_c$ family analogous to the iron pnictides? Here we focus on cobalt, the transition metal adjacent to iron in the periodic table. Like iron, cobalt is a magnetic element; we therefore expect it to exhibit a delicate interplay between magnetism and superconductivity.

Several cobalt-based analogues of iron-based superconductors have been synthesized, and superconductivity with $T_c$ ~ 4 K was observed in 111-type LaCoSi [13] and Y- or Fe-substituted 122-type $LaCo_2B_2$ [14]. In the 1111-type family, which holds the highest $T_c$ among iron-pnictide superconductors (exceeding 50 K [15,16]), cobalt substitution has also been explored. For example, superconductivity emerges in Co-doped SmFeAsO at 15.2 K [17]. However, fully Co-based 1111-type compounds (LaCoO*X*, *X* = P, As) are ferromagnets [18], and no superconductivity has been reported in these materials.

*yinzhiping@bnu.edu.cn

Given that the $3d$ shell in trivalent cobalt ($3d^6$) is closer to half-filling than that of divalent cobalt ($3d^7$) and thus is expected to exhibit enhanced electron correlations—a feature central to the emergence of unconventional superconductivity—we consider that it warrants further investigation. Here we design a trivalent cobalt-based compound, BaCoAsO, as an alternative analogue of LaFeAsO [6], with which it shares the same nominal $3d$ occupancy. We investigate its energetics, lattice dynamics, electronic structures, and spin excitations using density functional theory (DFT) and its combination with dynamical mean-field theory (DFT+DMFT) [19,20]. Our results indicate that it is a promising candidate for superconductivity.

Structurally, the predicted BaCoAsO compound crystallizes in the *P*4/*nmm* space group, the same as LaFeAsO, with an equivalent CoAs layer (analogous to the FeAs layer) but a different stacking of the BaO layer compared to the LaO layer. It is energetically favored by as much as 296 kJ/mol relative to existing compounds and is dynamically stable. The electronic states are dominated by the Co $3d_{x^2-y^2}$ orbital, supplemented by the Co $3d_{xz/yz}$ orbitals. In the DFT+DMFT-optimized structure, two Fermi-surface pockets are centered at the $\Gamma$ point and two additional pockets at the M point, closely resembling those in most iron-pnictide superconductors. A strong competition exists between the ferromagnetic (FM) order, as observed in cobalt 1111-type compounds [18], and stripe-type antiferromagnetic order, as in the parent compounds of iron-based superconductors [21]. The relative strength of the coexisting ferromagnetic and antiferromagnetic spin excitations depends strongly on the crystal structure, especially the As height: the lower As height obtained from DFT optimization favors ferromagnetic fluctuations, whereas the higher As height from DFT+DMFT favors antiferromagnetic fluctuations. In the DFT+DMFT-optimized structure, we obtain strong antiferromagnetic spin excitations centered at the commensurate wave vector (H, K) = (1, 0) and much weaker ferromagnetic spin excitations. Hole doping further suppresses the ferromagnetic excitations and makes the overall dispersion and the low-energy momentum distribution of the spin excitations very similar to those in superconducting K-doped $BaFe_2As_2$. Since unconventional superconductivity is closely tied to the suppression of stripe antiferromagnetism [21,22] and is believed to be mediated by the associated spin fluctuations [8,23], this close resemblance in the spin excitations suggests that BaCoAsO is a promising platform for exploring unconventional high-temperature superconductivity.

## II. METHODS

To determine the ground-state crystal structure of BaCoAsO, global-structure search is performed using a particle-swarm optimization method as implemented in the CALYPSO code [24]. The total energy calculations are carried out using the projector augmented-wave method as implemented in the Vienna *Ab initio* Simulation Package (VASP) [25–29]. For the exchange-correlation potential, the Perdew-Burke-Ernzerhof (PBE) parametrization of the generalized gradient approximation (GGA) is applied [30], unless otherwise explicitly stated. For comparison, the local density approximation (LDA) is employed in a few specifically indicated cases [31].

First-principles calculations based on density functional theory (DFT) [31,32] are carried out using the linearized augmented plane-wave method as implemented in WIEN2k [33]. The same DFT calculations are also performed using the Quantum ESPRESSO (QE) package [34,35], which is further used to compute the phonon dispersion to verify the lattice dynamical stability. The band structures obtained from the two codes are in good agreement.

To account for electronic correlation effects, we perform DFT+DMFT calculations using the eDMFT code [36]. We treat the Co $3d$ orbitals as the impurity in the Anderson impurity model and solve the impurity problem using the continuous-time quantum Monte Carlo (CTQMC) method [37]. The electronic charge is computed self-consistently from the DFT+DMFT density matrix. On-site Coulomb repulsion $U$ and Hund’s $J$ are set to 5.0 and 0.8 eV, respectively, and the temperature is set to 232 K.

Building on the converged DFT+DMFT calculations, we further calculate the dynamical spin structure factor by incorporating the two-particle vertex function, which is sampled by CTQMC. The dynamical spin susceptibility is obtained by solving the Bethe-Salpeter equation,

$$\chi(q,\omega) = [\chi_0^{-1}(q,\omega) - \Gamma]^{-1}$$

where $\chi_0(q,\omega)$ is the nonlocal one-particle polarization bubble evaluated from the DFT+DMFT Green’s function, and $\Gamma$ is the irreducible particle-hole vertex. Further details are given in Ref. [9]. The dynamical spin structure factor $S(q,\omega)$ is given by

$$S(q,\omega) = \chi''(q,\omega)/[1 - \exp(-\hbar\omega/k_BT)]$$

where $\hbar$ is the reduced Planck constant, $k_B$ is the Boltzmann constant, and $T$ is the temperature.

In this paper, the wave vectors of phonons and electrons are expressed in reciprocal-lattice units of the two-Co unit cell (FIG. 1), while the paramagnon wave vectors are expressed in reciprocal-lattice units of the four-Co ($\sqrt{2} \times \sqrt{2} \times 1$) supercell of FIG. 1. The Co $3d$ orbitals are defined with local $x$- and $y$-axes aligned along the nearest-neighbor Co-Co bond directions.

# III. RESULTS AND DISCUSSIONS

## A. Structural search

Our structural search reveals that the lowest-energy configuration is characterized by $P4/nmm$ symmetry. Fully relaxed crystal structures are shown in Table I and FIG. 1. The optimized structural parameters show appreciable variations in the Co-As bond length and interlayer distance across different computational approaches, reflecting the influence of both the exchange-correlation functional and the treatment of electronic correlations. Notably, the As height will be shown to be closely related to the magnetic properties discussed below.

TABLE I Crystal structure parameters of BaCoAsO. The lattice constants are optimized to $a$=$b$=4.05 Å and $c$=8.86 Å using DFT-GGA (VASP). With the lattice constants fixed at these values, the internal atomic coordinates are optimized using DFT-LDA, DFT-GGA, LDA+DMFT and GGA+DMFT (WIEN2k and eDMFT). The resulting crystal structures are denoted S1 (DFT-GGA), S2 (GGA+DMFT), and S3 (LDA+DMFT).

| | Methods | DFT-LDA | DFT-GGA | LDA+DMFT | GGA+DMFT |
|---|---|---|---|---|---|
| | | | S1 | S3 | S2 |
| Atoms | Site | z | z | z | z |
| Co | 2a (0.25, 0.75, 0) | 0 | 0 | 0 | 0 |
| As | 2c (0.25, 0.25, z) | 0.125 | 0.129 | 0.146 | 0.148 |
| Ba | 2c (0.25, 0.25, z) | 0.667 | 0.666 | 0.657 | 0.651 |
| O | 2c (0.25, 0.25, z) | 0.355 | 0.361 | 0.371 | 0.374 |
| As height (Å) | | 1.106 | 1.140 | 1.296 | 1.311 |
| Co-As bond (Å) | | 2.305 | 2.321 | 2.402 | 2.415 |

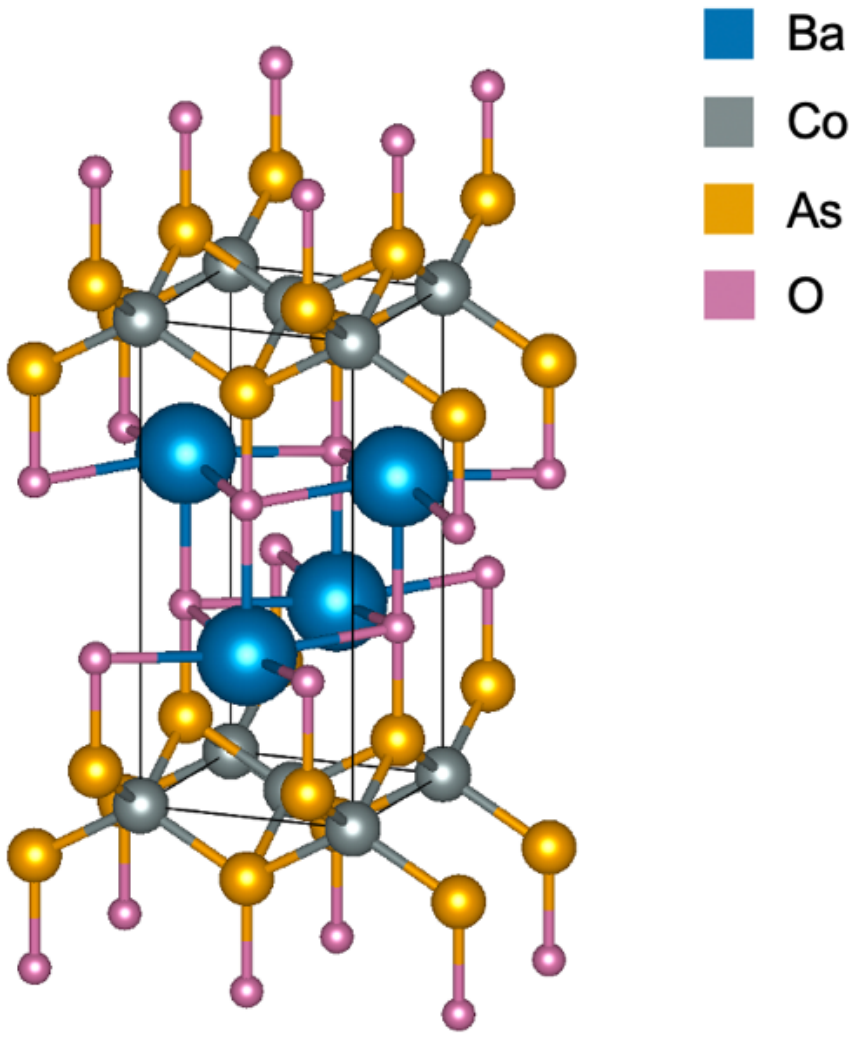

FIG. 1 Crystal structure of BaCoAsO.

This structure closely resembles the LaFeAsO parent compound, in which the transition-metal atoms form a square lattice and are tetrahedrally coordinated by As atoms lying alternately above and below the transition-metal plane. While the TM-Pn bond length obtained from DFT structural optimization deviates from that of LaFeAsO (2.4120(10) Å [6]), the DMFT-optimized structure yields a comparable value. However, the Ba-O layer is essentially different. Note that O atoms occupy the 2c Wyckoff position in BaCoAsO, while they occupy the 2b position in LaFeAsO: here the O atoms no longer form tetrahedra around Ba but lie in the same plane as Ba. We compare the energy of this structure to the energy of the structure isostructural to LaFeAsO, i.e., O atoms occupy the 2b Wyckoff position. The energy difference between the two $P4/nmm$ structures is about 0.8 eV per formula unit, which establishes that BaCoAsO adopts a distinct structure from LaFeAsO. Nevertheless, given the overall structural resemblance to iron-based pnictides, this system provides an intriguing platform for exploring potentially analogous magnetic phenomena and their relevance to unconventional superconductivity.

## B. Energetics and lattice dynamics

To assess the stability of the candidate structure, we examine its formation energy and phonon dispersion. As shown in FIG. 2, the calculated phonon dispersion exhibits no imaginary frequencies, indicating that this structure is dynamically stable. We further evaluate the thermodynamic stability by computing formation energies for several synthetic routes from known precursors (Table II), using VASP [25–29]. All routes are strongly exothermic, indicating that BaCoAsO is thermodynamically stable and amenable to experimental synthesis.

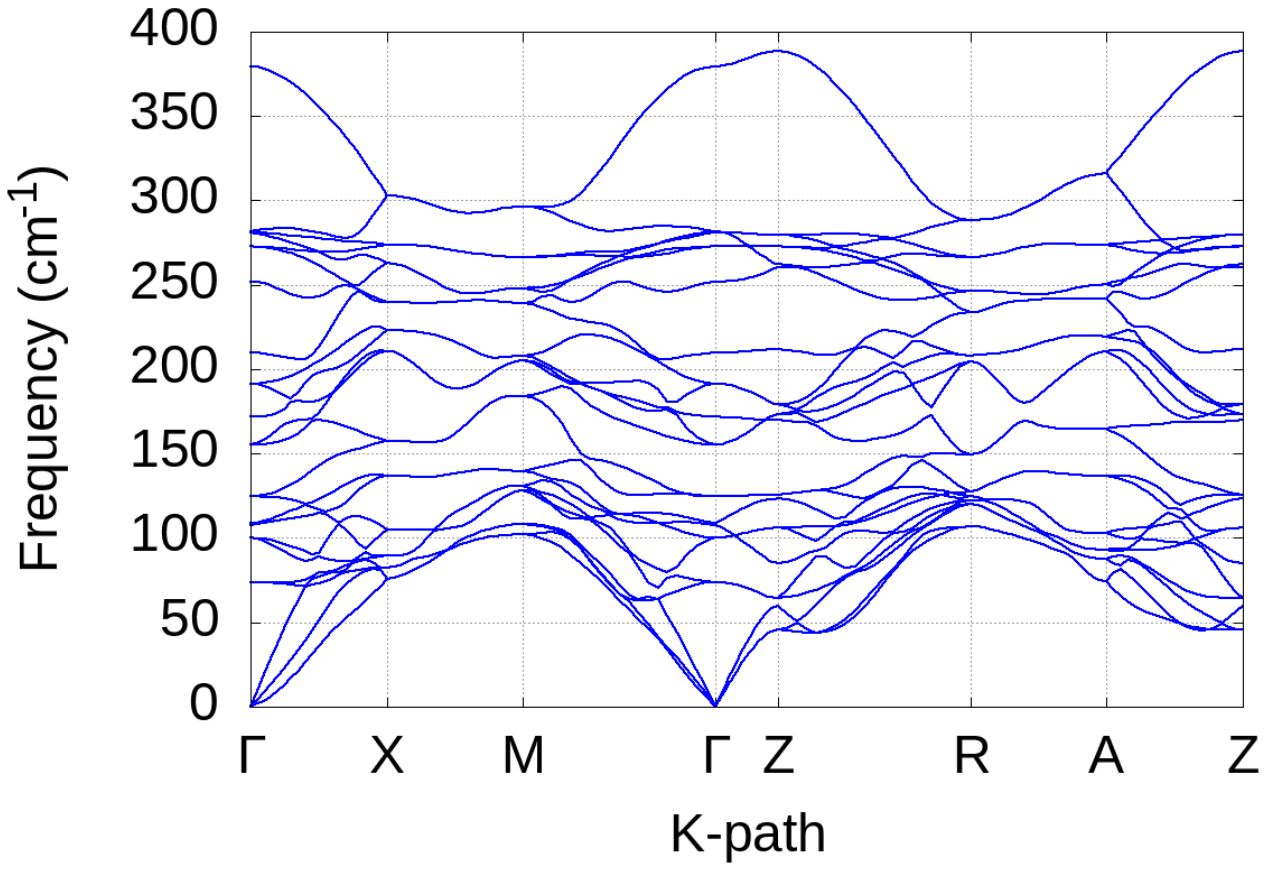

FIG. 2 Phonon spectra of BaCoAsO along high-symmetry paths.

TABLE II Proposed synthesis reactions and their exothermic heats.

| Designed chemical reaction | exothermic heat (kJ/mol) |
| --- | --- |
| $\frac{2}{3}\mathrm{Ba} + \frac{1}{3}\mathrm{BaAs_3} + \mathrm{CoO}$ | 295.74 |
| $\frac{1}{2}\mathrm{Ba} + \frac{1}{2}\mathrm{BaAs_2} + \mathrm{CoO}$ | 263.55 |
| $\frac{1}{4}\mathrm{Ba} + \frac{1}{4}\mathrm{Ba_3As_4} + \mathrm{CoO}$ | 85.90 |

## C. Electronic structure

We present in FIG. 3 the electronic structures calculated with both DFT-GGA and GGA+DMFT for the crystal structures S1 and S2 (defined in Table I), illustrating the effect of electronic correlations and structure geometry. The electronic states around the Fermi level are dominated by the Co $3d_{x^2-y^2}$ orbital, with substantially smaller contributions from the $3d_{xz/yz}$ orbitals. Two bands of Co $3d_{x^2-y^2}$ and $3d_{xz/yz}$ orbital character cross the Fermi level along both the Γ – X and Γ – M directions. At the DFT level, increasing the As height from 1.14 Å (structure S1, FIG. 3a) to 1.32 Å (structure S2, FIG. 3b) leads to an upward shift of the $3d_{x^2-y^2}$-dominated bands. In particular, it causes a narrowing of the $\alpha$ band along Γ-M, also dominated by the $3d_{x^2-y^2}$ orbital, which indicates an enhanced kinetic-frustration effect upon increasing the As height [38]. After including electronic correlations *via* DMFT (FIG. 3d-f), the bands around the Fermi level narrow appreciably, especially the $\alpha$ band and the $3d_{xz/yz}$-dominated bands in the -0.5 to -0.3 eV range; the effect is more pronounced for the S2 structure, providing another indication of enhanced kinetic frustration at the increased As height. The mass enhancements at the Fermi level, evaluated from the local self-energy, are about 2.62 and 1.82 for the Co $3d_{x^2-y^2}$ and $3d_{xz/yz}$ orbitals, respectively, in the S1 structure (see Table III). These numbers are somewhat larger than those in $BaCo_2As_2$ (2.05 and 1.61, respectively) [39]. For the S2 structure, they increase to 2.85 and 2.18 due to the kinetic-frustration mechanism [38], accompanied by a small charge redistribution to the Co $3d_{xy}$ orbitals (see Table III).

Another notable feature of the calculated electronic structures is the evolution of the dispersive band along the Γ – Z direction (FIG. 3), which is composed of Ba $5d$, As $4p$, and Co $3d_{z^2}$ orbital characters. When the As height is increased from the S1 to the S2 structure, it exhibits a pronounced downward shift and crosses the Fermi level in the DFT-GGA calculation (FIG. 3a, b). A similar downward shift is observed upon incorporating local electronic correlations *via* GGA+DMFT, accompanied by an upward shift of a lower-lying band, with the two bands intersecting slightly below the Fermi level (FIG. 3d, e), which could lead to a nontrivial topological change of the band structure [40]. Taken together, these features highlight the sensitivity of the low-energy electronic structure to both structural geometry and electronic correlations.

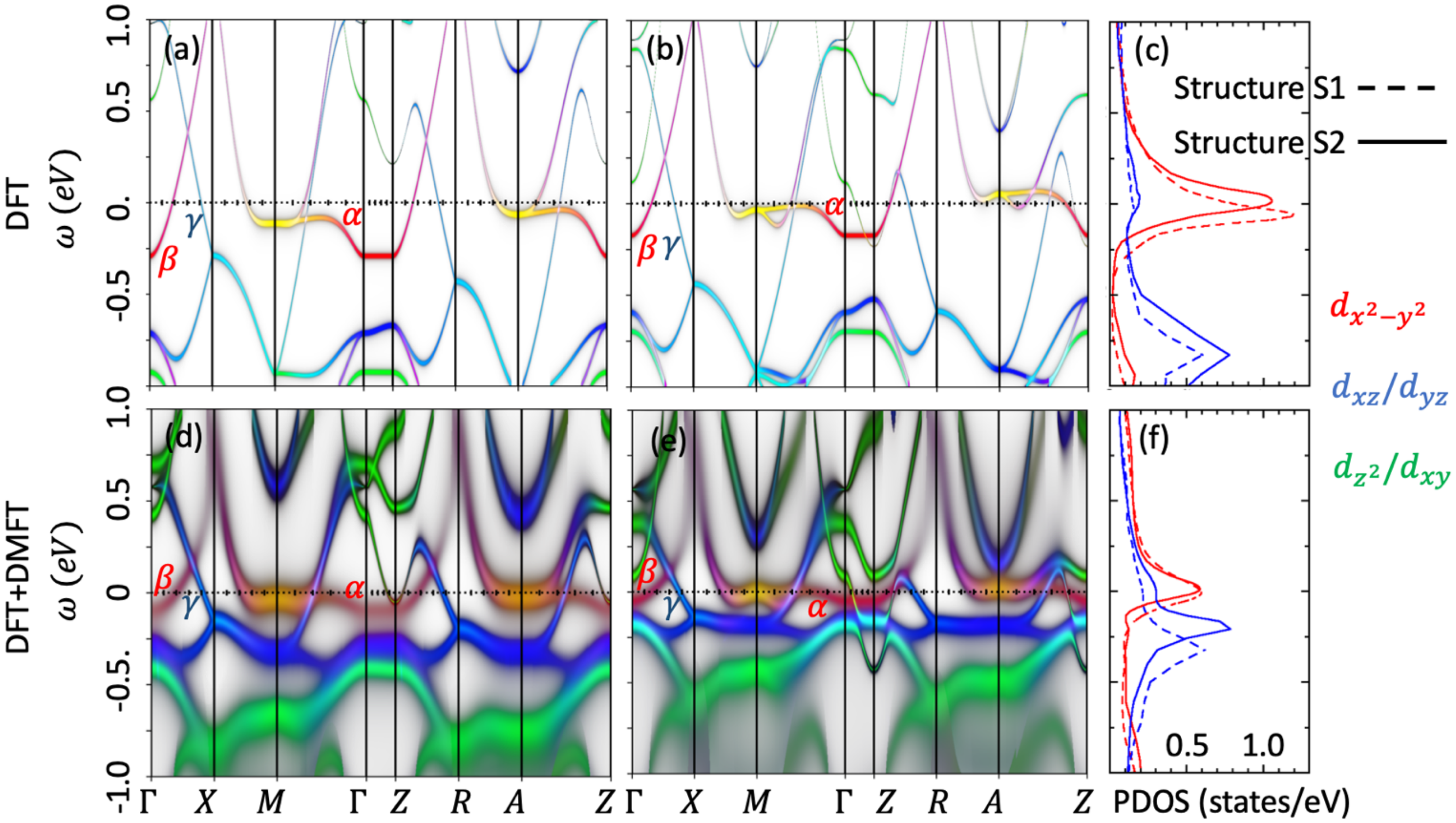

FIG. 3 Electronic structure of BaCoAsO for crystal structures S1 (left column) and S2 (middle column) calculated using DFT-GGA (top row) and GGA+DMFT (bottom row). (a, b) DFT-GGA band structures and (d, e) GGA+DMFT momentum-resolved spectral functions $A(k, \omega)$. (c, f) Projected density of states of the Co $3d_{x^2-y^2}$ and $3d_{xz/yz}$ orbitals calculated with DFT-GGA (c) and GGA+DMFT (f) for structure S1 (dashed lines) and structure S2 (solid lines). Comparison within a column isolates the effect of local electronic correlations, whereas comparison within a row isolates the effect of structural change. The contributions from the Co $3d_{x^2-y^2}$, $3d_{xz/yz}$, and $3d_{z^2/xy}$ orbitals are denoted by red, blue, and green, respectively. Other colors indicate mixed contributions from multiple Co $3d$ orbitals.

The close resemblance between the CoAs layer in BaCoAsO and the FeAs layer in iron pnictides is particularly intriguing in light of the strong sensitivity of the low-energy electronic structure of iron pnictide superconductors to structural geometry [38, 41, 42]. In most iron pnictides, the Fermi surfaces consist of two- or three-hole pockets centered at the Γ point and two electron pockets centered at the M point, which are reasonably nested by the antiferromagnetic wavevector $q_{AFM}$ = (H, K) = (1, 0). Within the spin-fluctuation scenario, these Γ-M inter-pocket spin excitations can mediate a sign-changing s± superconducting state [8,23]. It is natural to ask whether BaCoAsO exhibits a similar Fermi surface configuration to establish it as another transition-metal-pnictide superconductor.

In FIG. 4, we show the Fermi surfaces calculated with GGA+DMFT for the S1 (top row) and S2 (bottom row) structures. Two electron pockets centered at the M point are present in both structures, similar to most iron pnictides (FIG. 4b, c, g, h). The distinction is at the Γ point: cylinder-like Fermi surfaces centered at the Γ point are present only in the S2 structure, but not in the S1 structure (FIG. 4a, f). This is due to hybridization between the $\beta$ and $\gamma$ bands together with a shift of the $\alpha$ band, which crosses the Fermi level in the S2 structure (FIG. 3e). Without hybridization, the $\gamma$ band would form a large hole pocket centered at the Γ point (FIG. 4d, e) while the $\beta$ band would form a large hole pocket centered at the X point (FIG. 4d, e). With hybridization included, these two bands intersect and form four-hole pockets displaced from the Γ point (FIG. 4a). However, as the pnictogen height is increased in the S2 structure, the $\alpha$ band crosses the Fermi level along the Γ–M direction (FIG. 3e) and forms a smaller hole pocket centered at the Γ point (FIG. 4f, i, j). As a result, the $\beta - \gamma$ band intersections are avoided, and the familiar two pockets centered at the Γ point are recovered. This configuration is highly favorable for supporting spin excitations analogous to those in iron pnictide superconductors. We compute and discuss the spin excitations in the following section.

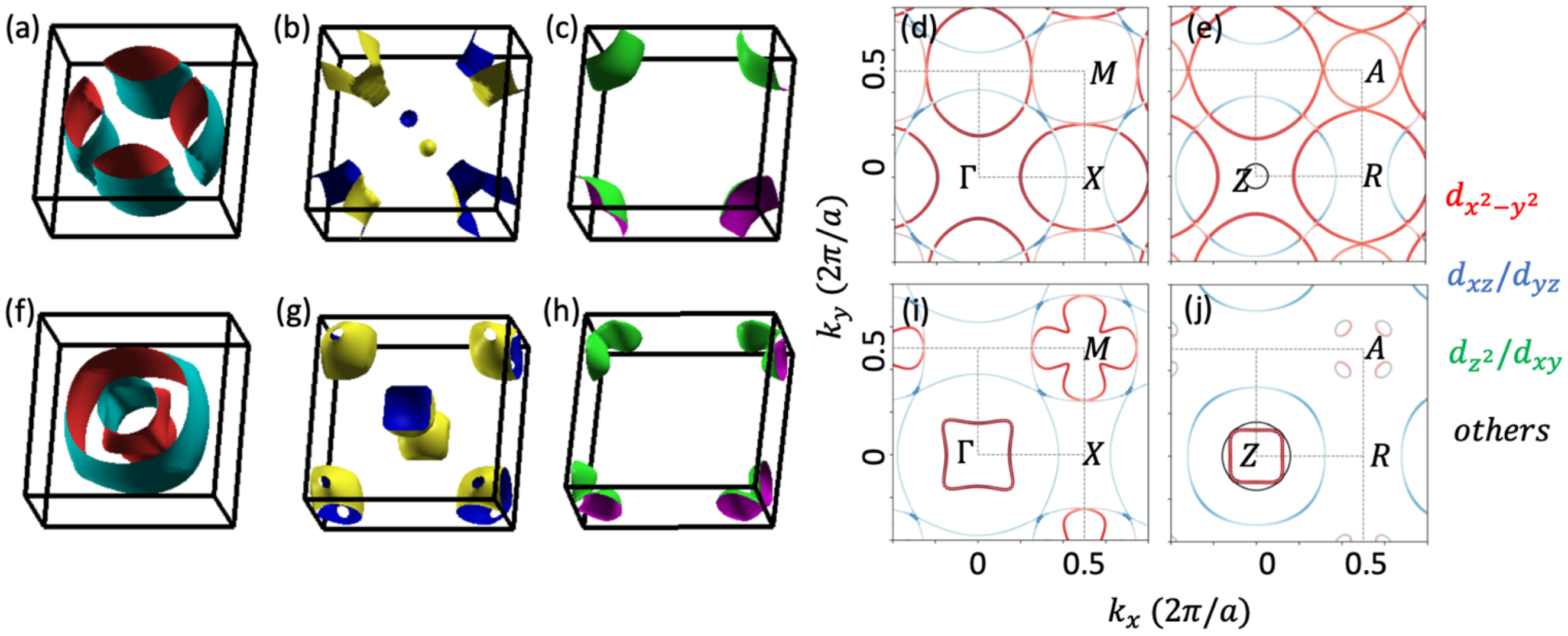

FIG. 4 Three-dimensional (3D) Fermi surfaces and orbital-resolved 2D Fermi surfaces for the S1 (top row) and S2 (bottom row) structures calculated with GGA+DMFT. In the 2D Fermi surfaces on the $\Gamma$ plane (d, i) and the Z plane (e, j), the red, blue, and green colors denote a dominant contribution from the Co $3d_{x^2-y^2}$, $3d_{xz/yz}$ and $3d_{z^2/xy}$ orbitals, respectively. Black indicates the dominant contribution comes from other orbitals instead of the Co $3d$ orbitals.

## D. Spin excitations

The GGA+DMFT calculated dynamical spin structure factors $S(q, \omega)$ with the two-particle vertex correction are shown in FIG. 5 for the S1, S2 and S3 structures. They exhibit their strongest intensity in the low-energy region at commensurate wavevectors (FIG. 5a, f, k). At higher energies, dispersive features can also be identified, although they are less clearly resolved in the S1 structure. These features are reminiscent of the spin dynamics reported for iron-based superconductors [9]. A distinctive feature of BaCoAsO, however, is the strong competition between FM and AFM spin fluctuations. Competing FM and AFM spin fluctuations in $SrCo_2As_2$ have been reported both theoretically [39] and experimentally [43].

To illustrate the competing FM and AFM spin fluctuations, we show the low-energy momentum-space distributions of $S(q, \omega)$ on the HK plane (L=0) with $\omega = 5\ meV$ for the S1 (FIG. 5b), S2 (FIG. 5l) and S3 (FIG. 5g) structures. The total $S(q, \omega)$ is further decomposed into intra- $(\alpha = \beta)$ and inter- $(\alpha \neq \beta)$ orbital contributions $S_{\alpha\beta}(q, \omega)$, where $\alpha, \beta$ are orbital indices. The dominant intra-orbital contribution comes from the Co $3d_{x^2-y^2}$ orbital, as shown in FIG. 5(c, h, m); the sub-leading intra-orbital contribution is from the Co $3d_{xz/yz}$ orbital shown in FIG. 5(d, e, i, j, n, o). This is consistent with the electronic structure discussed above: the Co $3d_{x^2-y^2}$ orbital dominates the low-energy states while the Co $3d_{xz/yz}$ orbital makes a sub-leading contribution.

In the DFT-GGA-optimized S1 structure, the low-energy magnetic susceptibility is dominated by FM spin fluctuations (FIG. 5a, b). As the pnictogen height increases, the balance gradually shifts toward AFM-dominated spin fluctuations (FIG. 5k, l). In an intermediate structure, constructed by averaging the atomic positions of the S1 and S2 structures, FM spin fluctuations remain dominant, but substantial AFM spin excitations are also present at the commensurate antiferromagnetic wavevector (H, K) = (1, 0) (not shown). For the LDA+DMFT-optimized S3 structure, the FM and AFM spin excitations are comparable in magnitude (FIG. 5f, g). Moving to the GGA+DMFT-optimized S2 structure, the AFM spin excitations eventually become dominant (FIG. 5k, l). This indicates that the As height is a key parameter that controls the competition between FM and AFM fluctuations. A lower As height (S1 structure) favors the FM state, whereas a higher As height (S2 structure) favors the stripe-AFM state.

More importantly, the commensurate AFM wave vector coincides with the momentum transfer connecting the hole and electron Fermi-surface pockets discussed above. The enhanced spin fluctuations at this wave vector establish a direct correspondence between the electronic structure and magnetic excitations, providing further support for a spin-fluctuation-mediated pairing scenario analogous to that proposed for iron-based superconductors [8,9]. On the other hand, the persistence of FM spin fluctuations even in the AFM-dominated regime raises the question of how the interplay between FM and AFM fluctuations, a feature distinct from the predominantly AFM case in iron-based superconductors, may influence the pairing symmetry. These findings make BaCoAsO a promising candidate for exploring unconventional superconductivity in the presence of competing magnetic fluctuations.

The strong sensitivity of the FM–AFM competition to structural geometry also suggests the possibility of tuning the magnetic fluctuations through chemical substitution. In particular, partial substitution of Sb for As may increase the pnictogen height, and substitution of Fe for Co may strengthen electron correlations, potentially enhancing AFM fluctuations relative to FM fluctuations and thereby favoring the emergence of unconventional superconductivity. In the next section, we explore the doping effect of substituting Co with Fe and show how the electronic structure and spin fluctuations evolve with doping.

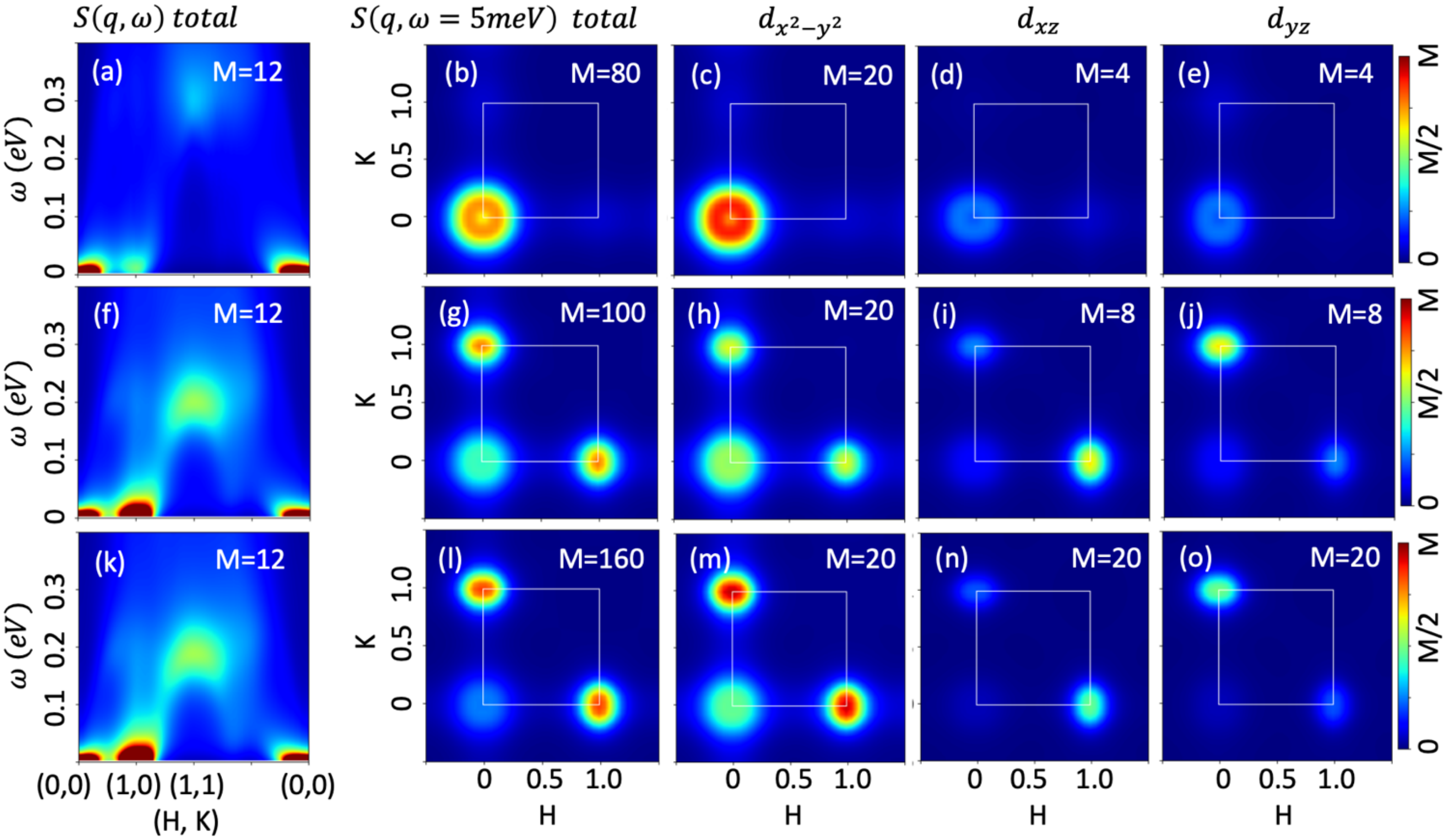

FIG. 5 Dynamical spin structure factor $S(q,\omega)$ in the paramagnetic state for the S1 (top row), S2 (bottom row), and S3 (middle row) structures calculated using GGA+DMFT with the vertex correction. (a, f, k) $S(q,\omega)$ along the high-symmetry path in the first Brillouin zone of the single-Co unit cell. (b-e, g-j, l-o) Two-dimensional distribution on the HK plane (L=0) at $\omega = 5\ meV$. (b, g, l) Total intensity, further decomposed into intra- and inter-orbital contributions of the Co $3d$ orbitals. The Co $3d_{x^2-y^2}$ orbital gives the leading intra-orbital contribution (c, h, m), while the $3d_{xz/yz}$ orbitals make the sub-leading intra-orbital contributions (d, e, i, j, n, o). The leading inter-orbital contribution (not shown) is between the $3d_{x^2-y^2}$ and $3d_{xz/yz}$ orbitals. The intensity of $S(q,\omega)$ is represented by the color bar on the right, with the maximum intensity M specified at the top-right corner of each panel.

## E. Doping effects

Hole doping at the Co site by substituting Fe for Co can change the $3d$ orbital occupation. We employ the virtual-crystal approximation to simulate this hole-doping effect for both the S1 and S2 structures. As shown in Table III, as the hole-doping level is increased from 0 to 0.3 hole/Co, the occupation of all Co $3d$ orbitals is gradually reduced and becomes closer to half filling for both structures. As a result, the mass enhancements for all Co $3d$ orbitals increase gradually, an effect that is more pronounced for the S2 structure, especially the Co $3d_{x^2-y^2}$ and $3d_{xz/yz}$ orbitals. The increased electronic correlations lead to subtle changes in the Fermi surfaces and the band structure around the Fermi level, which, combined with the vertex correction, give rise to drastic changes of the spin excitations.

We show in FIG. 6 the GGA+DMFT-calculated $S(q,\omega)$ in the paramagnetic state for structures S1 (top row) and S2 (bottom row) with 0.1, 0.2, and 0.3 hole/Co doping. For the S1 structure, the low-energy FM spin excitations are strongly suppressed, whereas the AFM spin excitations are enhanced upon increasing hole doping (FIG. 6a-f). What is more interesting occurs in the S2 structure. With increasing hole doping, the low-energy AFM spin excitations remain strong and almost unchanged, while the FM ones are strongly reduced and become negligible (FIG. 6j-l), a regime that favors AFM spin-fluctuation-mediated unconventional superconductivity. The higher-energy spin excitations are enhanced by hole-doping (FIG. 6g-i). The paramagnon bandwidth along the (1,0) – (1,1) direction is gradually reduced from ~200 meV in the parent compound to ~50 meV at 0.3 hole/Co doping. This reduction is mainly due to the substantially enhanced electronic correlations of the Co $3d_{xz/yz}$ orbital, which makes the largest contribution to the higher-energy spin excitations around the (1, 1) point. Electron-correlation-controlled spin-wave bandwidth has been observed in iron pnictides [44], where the As height is a key tuning parameter for manipulating the strength of electron correlations [38].

Most importantly, upon hole doping, the spin excitations in the GGA+DMFT-optimized S2 structure, including the overall paramagnon dispersion and the low-energy momentum-space distribution on the HK plane, become very similar to those in K-doped $BaFe_2As_2$ (e.g., $Ba_{0.6}K_{0.4}Fe_2As_2$) [9]. If spin fluctuations play the essential role in mediating superconductivity in iron-based superconductors, these close similarities in the spin excitations provide a strong case that the hole-doped BaCoAsO is a promising candidate for unconventional high-temperature superconductivity.

TABLE III Mass enhancements and occupation of the Co $3d$ orbitals for the S1 and S2 structures calculated with GGA+DMFT for the parent compound and under hole doping.

| | | Mass enhancement | | | | Orbital occupation | | | |
|---|---|---|---|---|---|---|---|---|---|
| Structure | Doping/Co | $x^2 - y^2$ | $xz/yz$ | $z^2$ | $xy$ | $x^2 - y^2$ | $xz/yz$ | $z^2$ | $xy$ |
| S1 | 0 | 2.62 | 1.82 | 1.56 | 1.38 | 1.27 | 1.40 | 1.42 | 1.51 |
| | 0.1h | 2.66 | 1.91 | 1.61 | 1.45 | 1.25 | 1.37 | 1.40 | 1.49 |
| | 0.2h | 2.68 | 2.01 | 1.62 | 1.48 | 1.23 | 1.34 | 1.38 | 1.48 |
| | 0.3h | 2.71 | 2.12 | 1.62 | 1.51 | 1.21 | 1.32 | 1.37 | 1.46 |
| S2 | 0 | 2.85 | 2.18 | 1.76 | 1.60 | 1.25 | 1.39 | 1.40 | 1.55 |
| | 0.1h | 2.97 | 2.35 | 1.79 | 1.65 | 1.23 | 1.36 | 1.39 | 1.53 |
| | 0.2h | 3.13 | 2.61 | 1.85 | 1.75 | 1.22 | 1.32 | 1.38 | 1.51 |
| | 0.3h | 3.31 | 2.94 | 1.89 | 1.84 | 1.21 | 1.29 | 1.38 | 1.49 |

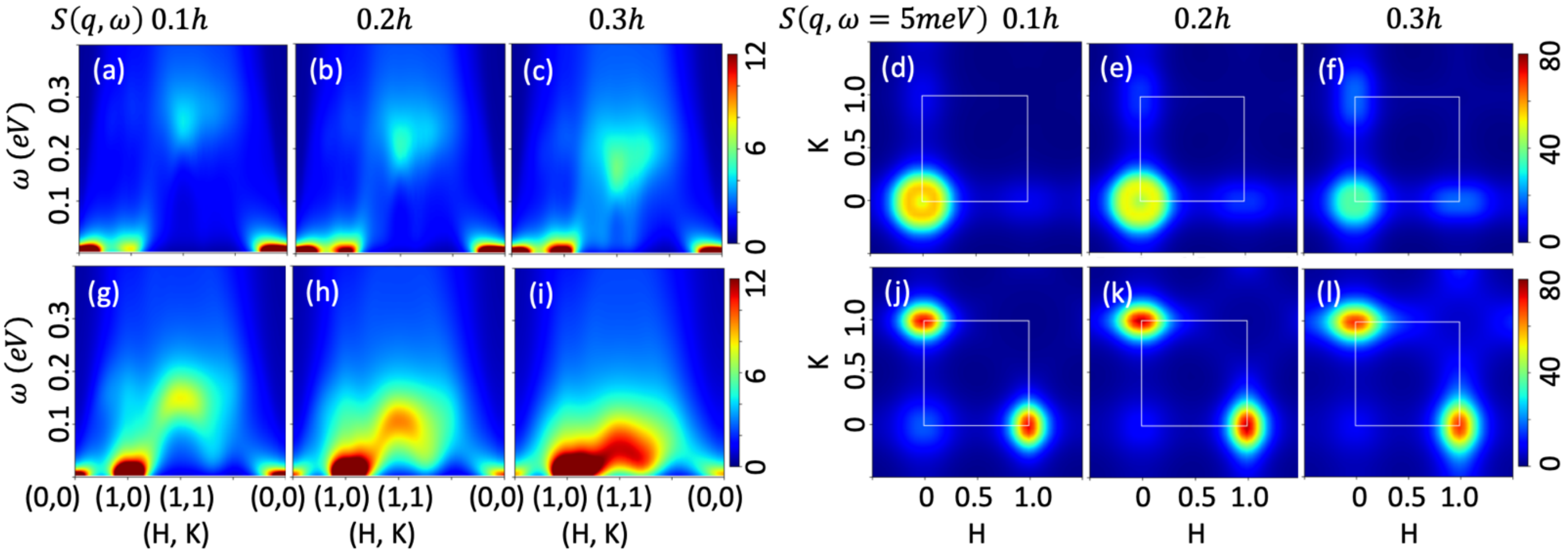

FIG. 6 Dynamical spin structure factor $S(q, \omega)$ in the paramagnetic state for the S1 (top row) and S2 (bottom row) structures with 0.1, 0.2, and 0.3 hole/Co doping calculated using GGA+DMFT with the vertex correction. (a-c) and (g-i) $S(q, \omega)$ along the high-symmetry path in the first Brillouin zone of the single-Co unit cell. (d-f) and (j-l) The corresponding two-dimensional distributions of the total intensity on the HK plane (L=0) at $\omega = 5\ meV$. The intensity of $S(q, \omega)$ is represented by the color bar on the right.

## IV. CONCLUSIONS

In this work, we identify hole-doped BaCoAsO as a promising candidate for unconventional high-temperature superconductivity. Our calculations reveal coexisting ferromagnetic and antiferromagnetic spin fluctuations in the parent compound, whose relative spectral weights are highly sensitive to the structural parameter, in particular the As height. As the pnictogen height increases from the DFT-optimized value to the DFT+DMFT-optimized value, the dominant magnetic excitations evolve from FM to AFM spin fluctuations. The FM fluctuations are further suppressed by hole doping and become negligible, whereas the AFM spin fluctuations remain strong. The strong low-energy spin fluctuations at the commensurate wavevector (H, K) = (1, 0), which connects the Fermi-surface pockets centered at the Brillouin zone center and corners, are reminiscent of those observed in iron-based superconductors, suggesting a high potential for spin-fluctuation-mediated superconducting pairing in BaCoAsO.

The strong structural and doping dependence of the magnetic excitations offers a possible route to tuning the FM–AFM competition through chemical substitution. It would be of particular interest to explore whether such tuning could lead to unconventional superconductivity and how the coexistence of FM and AFM fluctuations would influence the pairing symmetry. Our findings thus provide a new perspective on the search for unconventional superconductivity in cobalt-based compounds.

## ACKNOWLEDGMENTS

This work was supported by the National Natural Science Foundation of China (Grant No. 12574155), the Fundamental Research Funds for the Central Universities (Grant No. 2243300003), the Innovation Program for Quantum Science and Technology (Grant No. 2021ZD0302800), and Beijing Municipal Undergraduate Innovation and Entrepreneurship Training Program (Grant No. 13100-311326240506).

---